# A Limitation of Decomposition Analysis: Uncertainty in Factor Hierarchy

**Author: Changin Jeon**

Department of Social Welfare / Applied Big Data, Sungkonghoe University
Email: ngc1275@naver.com

**Abstract**

Decomposition analysis is widely used to allocate an observed change in an aggregate demographic outcome to changes in population size, composition, marriage, fertility, and other underlying factors. Most methodological discussions focus on how interaction terms should be allocated, how sequential replacement should be ordered, or how changes between two endpoints should be connected. A logically prior issue, however, receives less attention: how the factors themselves should be hierarchically defined. In Korean fertility research, a commonly used representation first stratifies the female population by age and then defines marital composition within age, followed by marital-status-specific or parity-specific fertility. This broad structure appears in a series of influential studies of Korean fertility change. Yet an alternative representation is equally valid: the female population may first be divided by marital status, after which the age composition of married and unmarried women is treated as a separate structural component. Such formulations can also be found in international demographic research, including Farid (1974) and Chaurasia (2011). This paper defines this issue as uncertainty in factor hierarchy. Using Korean data for women aged 15–49 from 2000 to 2025, the same age-by-marital-status joint distribution is represented in two exactly equivalent ways: an age-first formulation and a marriage-first formulation. Applying the same Shapley decomposition rule to both representations yields the same total change in births but markedly different component contributions. For the decline of approximately 382,789 births between 2000 and 2025, the age component is -20,935 and the marriage component -354,824 under the age-first formulation. Under the marriage-first formulation, the corresponding values are -246,057 and -134,064. The normalized $L_1$ distance between the two contribution vectors is 117.64% of the absolute aggregate change, while the largest single-component difference is 58.81%. In contrast, the combined age-plus-marriage structural contribution differs by only about 1.14%. These findings do not imply that either hierarchy is incorrect. Rather, they show that factor-specific decomposition results are conditional on a substantive representation choice that cannot be resolved by an allocation rule alone. Decomposition studies should therefore state their factor hierarchy explicitly and, where substantively plausible alternatives exist, report the sensitivity of their conclusions to alternative hierarchical representations.

# 1. Introduction

Decomposition analysis seeks to answer a deceptively simple question: when an aggregate outcome changes, how much of that change should be assigned to each of its underlying factors? In fertility research, a decline in the total number of births may be associated with changes in the number of women of reproductive age, the age composition of women, the proportion married, marital fertility, nonmarital fertility, parity composition, education, income, or other socioeconomic characteristics. Decomposition techniques turn these joint changes into additive component contributions. The statistical and demographic literature has developed a rich set of methods for this purpose. Kitagawa (1955) provided a classical decomposition of differences in aggregate rates into compositional and rate components. Das Gupta (1978) generalized decomposition to several factors and developed a symmetric solution to problems involving interaction and order dependence. His later manual systematized standardization and decomposition as closely related demographic methods. Other approaches followed. The Shapley value averages marginal contributions over all possible player orders. Owen's value incorporates an a priori grouping of players. Stepwise replacement algorithms were developed for multidimensional demographic measures, while derivative-based and continuous-change approaches provided alternative ways of defining factor contributions along a path between two demographic states. Vaupel and Canudas-Romo (2002) distinguished direct and compositional change in population averages, and Canudas-Romo (2003) provided a broad treatment of decomposition methods in demography. These methods address fundamental problems. Yet they generally begin after the factor set has already been specified.

The present paper focuses on a logically prior question: What counts as a factor in the first place, and which factor should be treated as hierarchically prior to another? Consider age and marital status. Their joint distribution may be factorized as

$$P(A, M) = P(A)P(M \mid A),$$

but equally as

$$P(A, M) = P(M)P(A \mid M).$$

Both are exact representations of the same joint distribution. Nevertheless, the first formulation defines “age composition” as the marginal distribution of age and “marital composition” as the age-specific proportion married. The second defines “marital composition” as the overall proportion married and “age composition” as the conditional age distributions within marital-status groups. A decomposition method may allocate interaction effects perfectly once these factors have been defined. It does not, however, determine which of these two representations should be used. This paper calls this problem uncertainty in factor hierarchy.

## 2. Symmetric and hierarchical traditions in decomposition

The classical Kitagawa decomposition treats differences in composition and differences in category-specific rates symmetrically. For a single classification factor, this yields an intuitive division between a compositional effect and a rate effect. With multiple factors, however, interaction terms create ambiguity. Das Gupta (1978) explicitly addressed the difficulty that sequential decompositions can depend on the order in which factor effects are calculated. His general method allowed multiple factors to be treated symmetrically without leaving uninterpreted interaction terms. This literature therefore made major progress on the allocation problem: once factors have been identified, how should their joint effects be distributed?

Kim and Strobino (1984) introduced a different perspective. They considered situations in which one of two factors could reasonably be regarded as more direct than the other with respect to the demographic event under study. They therefore treated the factors hierarchically rather than symmetrically, distinguishing their method conceptually from those of Kitagawa and Das Gupta. Their method was presented as a balanced version of the Cho–Retherford hierarchical decomposition. Chevan and Sutherland (2009) later described the Cho–Retherford and Kim–Strobino methods as hierarchical strategies whose results are conditioned by the order in which variables enter the decomposition. This is the most important methodological precedent for the present study. The difference is that Kim and Strobino ask how a decomposition should be performed when a hierarchy is substantively given. The present paper asks what happens when more than one hierarchy is substantively defensible. Thus the uncertainty addressed here is not merely the order in which a fixed set of variables is mechanically replaced. It concerns the conditional definition of the variables themselves.

The Shapley value solves order dependence by averaging the marginal contribution of each player across all possible orders. This provides a principled symmetric allocation for a given game and a given player set. But the Shapley value does not define the players. If age composition is represented by $P(A)$ in one specification and by $P(A \mid M)$ in another, the underlying decomposition games are not identical even though both reproduce the same demographic population. Similarly, the Owen value allows an a priori union structure and allocates value first across unions and then within unions. Yet the union structure itself must be supplied in advance. These methods therefore address allocation conditional on a representation, rather than uncertainty over the representation itself.

## 3. The implicit hierarchy in Korean fertility decomposition

A substantial line of Korean fertility research has decomposed fertility or the total number of births into population, marriage, and fertility components. Lee (2012) decomposed the decline in Korean TFR into changes in marriage and marital fertility and found the declining proportion married to be a major driver of long-run fertility decline. Lee (2018) examined fertility change from 2000 to 2016 and showed that the rise in marital fertility after the expansion of pronatalist policy was offset by a rapid decline in the fraction of women married. Lee (2019) extended the analysis to the total number of births, emphasizing changes in the female population, the proportion married, and marital fertility. Lee (2023) further decomposed changes in births into female population, marriage, and parity-specific marital fertility, finding a major long-run role for declining marriage and strong period-specific effects of marital fertility, particularly first-birth fertility. Recent work has broadened the same demographic logic. Kye (2026), using Korean administrative register data, examined household labor income and decomposed changes in fertility and births into the number of women, the proportion married, and marital fertility across age and income groups. Recent KIHASA research also analyzes population, marriage, and fertility as distinct demographic mechanisms in fertility change and in the 2024 rebound in births. The official KIHASA publication dates of these two reports are 2025. The detailed formulas differ across these studies. It would therefore be misleading to describe them as using one identical decomposition equation. Their common structural feature, however, is that age or age-specific female population typically appears upstream, while marital composition and fertility are defined within that age structure. A stylized representation is (female population by age) X (marital composition within age) X (fertility within age and marital status).

In more detailed studies, additional layers such as parity or socioeconomic characteristics may be nested further within this structure. This hierarchy is substantively plausible. The methodological question raised here is not whether it should be abandoned, but whether the resulting component contributions should be interpreted as hierarchy-independent quantities.

## 4. Alternative demographic hierarchies

International demographic research demonstrates that age-first nesting is not the only plausible representation. Farid (1974) analyzed components of marital fertility by separating the roles of fertility and the age composition of women at risk and used standardization and decomposition to evaluate changes in legitimate births. Chaurasia (2011) provides an especially useful contrast. His decomposition of the Indian birth rate distinguished four factors: individual marital fertility, the age distribution of married women, the proportion of reproductive-age women who were married, and the proportion of reproductive-age women in the total population. In his notation, the birth rate was represented as a product of the form

$$b = admp,$$

where $d$ explicitly represents the fertility impact of the age distribution of married women. Thus marriage is not merely an age-specific conditional ratio. The married population is formed as a substantive group, and its internal age distribution becomes a distinct structural component. For India between 1986 and 2006, Chaurasia reported separate contributions from marital fertility, the age distribution of married women, the proportion married, and the reproductive-age population share. Importantly, neither Farid nor Chaurasia was attempting to study hierarchy uncertainty. They selected a substantively meaningful decomposition and applied it. Their importance for the present paper lies elsewhere: they show that alternative hierarchies are not merely artificial algebraic transformations. They have substantive precedent in demographic analysis.

## 5. Two equivalent parameterizations of Korean births

Let $N$ denote the total number of women of reproductive age, $s_a$ the share of women in age group $a$, $m_a$ the proportion married within age group $a$, and $f_a^M$ and $f_a^U$ the fertility rates of married and unmarried women.

Then births are

$$B = N \sum_a s_a \left[ m_a f_a^M + (1 - m_a) f_a^U \right].$$

The hierarchy is (N)->(age composition) -> (marital composition within age) -> (fertility). An additional difference from some earlier Korean applications is that age-specific female population is factorized into total female population and age composition,

$$P_a = N s_a.$$

This permits population size and age composition to be reported separately.

Let $M = \frac{N^M}{N}$ be the overall proportion married, and let $s_a^M = \frac{P_a^M}{N^M}, \quad s_a^U = \frac{P_a^U}{N^U}$ be the age distributions of married and unmarried women. Then the same number of births is

$$B = N \left[ M \sum_a s_a^M f_a^M + (1 - M) \sum_a s_a^U f_a^U \right].$$

The hierarchy is now N -> marital composition -> age composition within marital groups -> fertility. The two parameterizations satisfy $s_a m_a = M s_a^M$ and $s_a(1 - m_a) = (1 - M) s_a^U$. They therefore contain exactly the same information.

**Table 1. Alternative hierarchical representations**

| Dimension | Age-first | Marriage-first |
| --- | --- | --- |
| Probability factorization | $P(A)P(M \mid A)$ | $P(M)P(A \mid M)$ |
| First structural component | Age composition | Marital composition |
| Conditional component | Marriage within age | Age within marital status |
| Meaning of age contribution | Change in marginal age distribution | Change in conditional age distributions |
| Meaning of marriage contribution | Change in age-specific marriage shares | Change in overall marriage share |
| Raw joint distribution | Same | Same |
| Aggregate births | Same | Same |

To isolate hierarchy dependence from allocation-rule dependence, the main analysis uses the Shapley value in both representations. For a fixed factor set $\mathcal{N}$, the Shapley contribution of factor $i$ is

$$C_i^{Sh} = \sum_{S \subseteq \mathcal{N} \setminus \{i\}} \frac{|S|!\,(K - |S| - 1)!}{K!} [v(S \cup \{i\}) - v(S)].$$

This is equivalent to averaging the marginal contribution of each factor over all possible replacement orders. The purpose is not to claim that Shapley is uniquely correct. It is to use the same exact and symmetric rule under both hierarchies so that the comparison is not driven by different allocation procedures.

Let $\mathbf{C}^A$ and $\mathbf{C}^M$ denote the resulting contribution vectors under the age-first and marriage-first formulations. The normalized overall distance is

$$D_1 = \frac{\sum_i \left| C_i^A - C_i^M \right|}{|\Delta B|},$$

and the normalized largest single-component difference is

$$D_\infty = \frac{\max_i \left| C_i^A - C_i^M \right|}{|\Delta B|}.$$

These are measures of differences between decomposition results, not fractions of the observed demographic change explained by hierarchy.

The empirical analysis covers Korean women aged 15–49 in seven five-year age groups over 2000–2025. The main variables are the female population, married and unmarried female populations, and married and unmarried births by age. The total reconstructed decline in births between 2000 and 2025 is -382,789 ($\Delta B$). Both parameterizations reproduce exactly the same endpoint birth totals.

**Table 2. Decomposition by factor hierarchy, 2000–2025**

| Component | Age-first | Marriage-first | Absolute difference |
|---|---|---|---|
| Female population size | -82,477 | -80,257 | 2,220 |
| Age structure | -20,935 | -246,057 | 225,122 |
| Marital structure | -354,824 | -134,064 | 220,760 |
| Married fertility | +76,047 | +78,227 | 2,180 |
| Unmarried fertility | -601 | -638 | 38 |
| Age + marriage structure | -375,759 | -380,121 | 4,362 |
| Total fertility behavior | +75,446 | +77,589 | 2,143 |
| Aggregate change | -382,789 | -382,789 | 0 |

Under the age-first formulation, the marital-structure contribution is approximately -354,824 or about 92.7% of the absolute total decline. The age-structure contribution is only -20,935, or about 5.5%. Under the marriage-first formulation, however, the age contribution becomes -246,057. approximately 64.3% of the decline, while the marriage contribution falls to -134,064 approximately 35.0%. This is not an arithmetic contradiction. Under the age-first formulation, delayed marriage appears primarily as declining age-specific proportions married. Under the marriage-first formulation, delayed marriage also changes the age distribution of the married female population, and that change is assigned to the age component. Thus a common demographic process can move between component labels when the hierarchical representation changes.

The combined structural contribution is much more stable than either of its internal components. Under the age-first formulation, $C_{\text{age}} + C_{\text{marriage}} = -375{,}759$, whereas under the marriage-first formulation it equals -380,121. The difference, 4,362 births, is about 1.14% of the absolute aggregate decline. Similarly, the combined fertility-behavior component differs by only about 0.56%, and the population-size component by about 0.58%. The empirical pattern is therefore striking: The broad conclusion that structural change played a dominant role is relatively stable, while the subdivision of that structural change into “age” and “marriage” is highly representation-sensitive. This pattern should not be interpreted as a general invariance theorem. It is an empirical finding under the present data, factor definitions, and decomposition rule.

## Question: How large is hierarchy dependence?

The normalized $L_1$ distance between the two contribution vectors is 117.64%. The normalized largest single-component difference is 58.81%. For context, separate analyses of the same fertility application found considerably smaller maximum differences when only the allocation method or temporal decomposition design was changed.

**Table 3. Maximum decomposition sensitivity under three analytic conventions**

| Analytic convention | Normalized $L_1$ distance | Normalized $L_\infty$ distance |
| --- | --- | --- |
| Allocation method | 7.94% | 2.58% |
| Temporal path/design | 33.50% | 12.04% |
| Factor hierarchy | 117.64% | 58.81% |

Thus, in this particular application, factor hierarchy>temporal design>allocation rule in terms of observed sensitivity. This is an empirical ranking, not a universal theorem about decomposition analysis.

Because the 2025 endpoint includes provisional or estimated information, the analysis was repeated with 2024 as the endpoint. The direct 2000–2024 comparison yields a normalized $L_1$ hierarchy distance of approximately 113.39% and a normalized $L_\infty$ distance of approximately 56.69%. The central finding therefore does not appear to be generated solely by the 2025 endpoint.

The findings do not invalidate previous Korean fertility decompositions. The age-first structure used in much of the Korean literature has strong substantive justification. Age is a fundamental dimension of fertility exposure, and age-specific marriage shares are demographically meaningful. The problem arises when a hierarchy-specific result is described as if it were a unique decomposition of reality. For example, saying “93% of the decline in births was due to marriage” may obscure the fact that this percentage is conditional on a particular factor representation. A more precise statement would be “Under a decomposition that first stratifies women by age and defines marriage within age, approximately 93% of the absolute decline is assigned to the marital-structure component.”. The distinction is not semantic. Under an alternative but algebraically equivalent hierarchy, a large part of the same demographic change is assigned to age structure.

## Question: “Is there a correct hierarchy?”

The present study does not attempt to declare either hierarchy correct. Both follow from the same probability identity,

$$P(A,M) = P(A)P(M|A) = P(M)P(A|M).$$

A researcher interested in marriage conditional on age may reasonably choose the age-first representation. A researcher interested in the age composition of married women as a demographic state may reasonably choose the marriage-first representation. Chaurasia's decomposition of Indian fertility provides an empirical precedent for the latter perspective. The appropriate hierarchy therefore depends partly on the substantive question. This is precisely why the hierarchy should be treated as an explicit analytic convention rather than an invisible background assumption.

## Practical recommendations

The main practical implication is straightforward. A decomposition study should explicitly report:

1. the aggregate identity being decomposed;
2. the factors or factor blocks;
3. their conditional or hierarchical relations;
4. the allocation rule;
5. the temporal design;
6. whether plausible alternative hierarchies were examined.

Where alternative hierarchies are substantively plausible, sensitivity analysis should be considered part of the interpretation of the decomposition rather than an optional numerical exercise. Moreover, when lower-level components are highly sensitive but their aggregate block is stable, both levels should be reported. This study compares only two hierarchical representations. It does not claim to enumerate every possible reparameterization. The meaning of “age contribution” is not identical under the two hierarchies. This is not a defect of the comparison; it is the methodological phenomenon under investigation. The primary numerical comparison uses the Shapley rule. Other allocation rules may produce different numerical distances, although the broader analysis suggests that hierarchy dependence is not unique to Shapley. Finally, the contributions reported here are accounting contributions, not causal effects. A decomposition identity alone does not identify the effect of a policy intervention on marriage or fertility.

The hierarchy problem can be embedded in a broader theory of parameterization and representation. Jeon (2026a), *Decomposition Analysis Using Harsanyi Dividends and Möbius Inversion: Hierarchy and Parameterization Uncertainty*, develops the idea that changing the parameterization of a decomposition problem can change the interaction structure that is subsequently allocated across factors.

## 6. Conclusion

Decomposition analysis offers an appealing language for translating aggregate demographic change into factor-specific contributions. Yet that language is not neutral with respect to how the factors are defined. For Korean fertility, an age-first representation and a marriage-first representation reproduce exactly the same data and exactly the same total number of births. Nevertheless, they produce sharply different answers to the question of how much of the decline in births should be described as an age effect and how much as a marriage effect. The broad structural contribution is relatively stable, while its internal allocation is not. The central implication is therefore methodological: decomposition result is conditional not only on data and an allocation rule, but also on the hierarchy used to define the factors themselves.

Researchers should make that hierarchy explicit, and substantive conclusions should be qualified when alternative plausible hierarchies generate materially different component contributions.

planned..

## Contact Me:

For questions, comments, corrections, or suggestions about this preprint, I would be very happy to hear from readers.

**Email:** ngc1275@naver.com

## Note on English and AI Assistance:

English is not my first language, and I am still developing my academic writing skills in English. In preparing this preprint, I used AI tools to assist with English translation.